\documentclass{article}
\ifdefined\XeTeXversion\usepackage[T1]{fontenc}\fi
\usepackage{spconf,amsmath,graphicx}
\usepackage[hidelinks]{hyperref}
\usepackage{etoolbox}
\usepackage{balance}
\title{Muguet: Precise Audio Editing --- Change What You Want, \\
Preserve the Rest}

\name{%
\begin{tabular}[t]{@{}c@{}}
\itshape
Hao Liang$^{1,*}$ \quad
Shangyue Jia$^{1,2,*}$ \quad
Xu Shen$^{3}$ \quad
Shiyu Lou$^{1,4}$ \quad
Siyu Chen$^{3}$ \quad
Jingru Ma$^{2}$ \\
\itshape
Enze Zhao$^{1}$ \quad
Wenhao Li$^{5}$ \quad
Lijian Yang$^{5}$ \quad
Yike Zhu$^{5}$ \quad
Jingbin Hu$^{5}$ \quad
Huakang Chen$^{5}$ \\
\itshape
Xupeng Liu$^{6}$ \quad
Yunxiang Chen$^{7}$ \quad
Houdun Liu$^{7}$ \quad
Su Feng$^{7}$ \quad
Lei Xie$^{5,\dagger}$ \quad
Liumeng Xue$^{1,\dagger}$
\end{tabular}%
}
\address{
$^{1}$Nanjing University \quad
$^{2}$Jilin University \quad
$^{3}$Waseda University \\
$^{4}$Tsinghua University \quad
$^{5}$Northwestern Polytechnical University \quad
$^{6}$Central South University \\
$^{7}$Shenzhen Pimei Technology Co., Ltd.
}

\begin{document}
\maketitle

\begingroup
\renewcommand{\thefootnote}{\ensuremath{*}}
\footnotetext{Equal contribution.\quad 
$^{\dagger}$Corresponding authors.}
\endgroup

\begin{abstract}
A key challenge in audio editing is to accurately follow natural-language instructions while preserving the content and acoustic attributes of non-target audio. To address this challenge, we propose Muguet, an audio editing system that combines supervised fine-tuning with reinforcement learning guided by fine-grained rubrics. In the ICASSP 2027 Audio Editing Challenge, Muguet achieves an exact match rate of 21.13\%, ranking second in the single-model track. Demos are available at \url{https://nju-aslp.github.io/Muguet/}.
\end{abstract}


\section{Introduction}
\label{sec:intro}

Instruction-based audio editing aims to modify specific content or attributes of audio according to natural-language instructions while preserving the consistency of non-target content. Recent advances in generative audio models have enabled natural-language control over various aspects of audio, including speech content, emotion, prosody, sound events, and musical style~\cite{stepeditx,minguniaudio,auk,dotsttsedit,cosyedit2,mmedit,yue2,voxcanvas}.

Given the open-ended nature of audio editing, multiple valid outputs may satisfy the same instruction, making evaluation based on a single reference insufficient. To address this, MMAE~\cite{mmae} introduces a large-scale benchmark covering diverse audio editing tasks, with fine-grained rubrics for evaluating instruction following and consistency preservation.

In this work, we propose Muguet, an audio editing system with a two-stage training strategy. We first construct a large-scale paired dataset and perform supervised fine-tuning (SFT) of AuK~\cite{auk} using LoRA~\cite{lora}. We then apply DiffusionART~\cite{diffusionart} with rewards based on fine-grained rubrics to jointly optimize instruction following and consistency preservation. In the challenge, Muguet achieves an exact match rate of 21.13\%, ranking second in the single-model track.

\section{Methods}
\label{sec:methods}

\subsection{AuK Backbone}

We adopt AuK~\cite{auk} as our backbone. Qwen2.5-Omni-3B~\cite{qwen25omni} jointly encodes the source audio and instruction, while an audio variational autoencoder (VAE) extracts acoustic features. A hybrid rectified-flow Transformer combines both representations to generate edited latents for VAE decoding.

\subsection{Supervised Fine-Tuning}

Following VoxCanvas-Edit~\cite{voxcanvas}, we freeze the pretrained parameters of AuK and update only the LoRA adapters in the Transformer. We retain AuK's conditional flow-matching objective. Given Gaussian noise \(\mathbf{z}_0\) and the target audio latent \(\mathbf{z}_1\), we construct the intermediate state through linear interpolation \(\mathbf{z}_t=(1-t)\mathbf{z}_0+t\mathbf{z}_1\). Conditioned on the input audio and editing instruction, the model predicts the velocity \(\hat{\mathbf{v}}_t\) at time \(t\). The training objective is
\begin{equation}
\mathcal{L}_{\mathrm{FM}}=
\frac{\|\mathbf{m}\odot(\hat{\mathbf{v}}_t-
(\mathbf{z}_1-\mathbf{z}_0))\|_2^2}
{\sum_i m_i},
\end{equation}
where \(\mathbf{m}\) is a mask that excludes padded positions.

\subsection{Reinforcement Learning with DiffusionART}

To further improve instruction following and consistency, we refine the LoRA adapters with DiffusionART~\cite{diffusionart}. For each input, the model first generates \(K\) candidate edits. Qwen3-Omni-30B-A3B-Instruct~\cite{qwen3omni} then judges each edit against fine-grained rubrics. The reward for candidate \(i\) is
\begin{equation}
r_i=0.55\,s_i^{\mathrm{IF}}
+0.25\,s_i^{\mathrm{C}}
+0.20\,s_i^{\mathrm{EM}},
\end{equation}
where \(s_i^{\mathrm{IF}}\) and \(s_i^{\mathrm{C}}\) are the pass rates for instruction following and consistency, respectively. The exact match indicator \(s_i^{\mathrm{EM}}\) equals 1 if all rubrics pass and 0 otherwise.

Let \(\mathbf{y}_i\) denote the final latent of candidate \(i\). For each input, DiffusionART computes the covariance between the final latents and rewards, then normalizes it by its root mean square (RMS) to obtain a shared update direction:
\begin{gather}
\mathbf{d}=\frac{1}{K}\sum_{i=1}^{K}
(r_i-\bar{r})(\mathbf{y}_i-\bar{\mathbf{y}}),\\
\mathbf{g}=\frac{\mathbf{d}}
{\max\!\left(\operatorname{RMS}(\mathbf{d}),\,10^{-5}\right)}.
\end{gather}
Bars denote group means. At each cached state, the target velocity is the rollout velocity plus \(\mathbf{g}\).

\section{Experimental Setup}
\label{sec:setup}

\subsection{Dataset}

\noindent\textbf{Task taxonomy.}
Following the task taxonomy of MMAE~\cite{mmae}, we organize audio editing tasks into three modalities, namely speech, sound, and music, and further categorize them by editing operation. Digital signal processing (DSP) techniques are employed for tasks such as source addition, removal, extraction, replacement, volume adjustment, dereverberation, and device simulation. Tasks such as speech content deletion and replacement, music style transfer, and emotion conversion involve teacher models for audio generation or editing.

\noindent\textbf{Audio sources and pair construction.}
Most audio comes from public datasets, supplemented by selected YouTube clips and proprietary recordings. We use Qwen3-TTS~\cite{qwen3tts}, dots.tts.edit~\cite{dotsttsedit}, and YuE2~\cite{yue2} to generate or edit some stems. For each sample, we randomly select stems, assign onset times and relative levels, and render the input and target audio according to the specified edit. Qwen3.5-27B~\cite{qwen35} generates a natural-language instruction from the stem metadata, mixing parameters, and editing operation. All training samples must pass quality checks.

\noindent\textbf{Data Statistics.}
The SFT dataset contains approximately 1.3M triplets of input audio, editing instruction, and target audio. The ART stage uses 12.8k triplets of input audio, editing instruction, and rubrics in the MMAE format~\cite{mmae}.

\subsection{Implementation Details}

We train both stages on 16 NVIDIA RTX PRO 5000 GPUs using AdamW. The LoRA adapters use rank~16, \(\alpha=32\).

SFT runs for three epochs with dynamic batching based on audio duration, accumulating 64 micro-batches globally per optimizer update. The learning rate increases linearly to \(5\times10^{-4}\) over the first 500 optimizer updates and then decays linearly. Conditioning is randomly dropped during training to support classifier-free guidance (CFG) at inference.

ART is initialized from the exponential moving average (EMA) of the SFT LoRA weights. Each rollout batch contains 32 inputs, with eight candidates generated per input using a 32-step Euler solver. The eight candidates are evenly divided into two disjoint groups, each used for one optimizer update. ART completes 800 optimizer updates with a peak learning rate of \(10^{-5}\) and a cosine decay schedule.

At inference, the model takes the input audio and the original editing instruction directly, with the Prompt Enhancer disabled. Sampling uses a 32-step Euler solver, a sway coefficient of~\(-1\), and a CFG scale of 2.

\begin{table}[t]
\vspace{-0.5em}
\centering
\setlength{\tabcolsep}{6pt}
\renewcommand{\arraystretch}{1.05}

\caption{Results on the MMAE Single development set.}
\label{tab:mmae}
\vspace{0.2em}
\begin{tabular*}{\columnwidth}{@{\extracolsep{\fill}}lrrr}
\hline
\textbf{System} & \textbf{EMR (\%)} & \textbf{IFR (\%)} & \textbf{CR (\%)} \\
\hline
AuK base & 7.58 & 42.12 & 75.78 \\
SFT & 11.63 & 42.42 & \textbf{91.88} \\
ART & \textbf{15.02} & \textbf{51.98} & 86.51 \\
\hline
\end{tabular*}

\vspace{-0.4em}

\caption{Results on the challenge test set.}
\label{tab:challenge}
\vspace{0.2em}
\begin{tabular*}{\columnwidth}{@{\extracolsep{\fill}}lrrr}
\hline
\textbf{System} & \textbf{EMR (\%)} & \textbf{IFR (\%)} & \textbf{CR (\%)} \\
\hline
Baseline & 7.00 & 40.07 & 73.99 \\
Ours & \textbf{21.13} & \textbf{63.15} & \textbf{86.48} \\
\hline
\end{tabular*}
\vspace{-0.8em}
\end{table}

\section{Evaluation and Results}
\label{sec:eval}

Evaluation uses a fixed revision of Qwen3-Omni-30B-A3B-Instruct. The evaluator judges each rubric three times, and a rubric passes if at least two judgments are positive. A sample counts as an exact match only if all its rubrics pass. Instruction following and consistency are computed per sample and then averaged across the dataset.

\textbf{Development Set Results.} Table~\ref{tab:mmae} reports results on all 1,003 samples in the MMAE Single development set~\cite{mmae}. The AuK base scores come from the challenge organizers' published baseline, which uses AuK with the Prompt Enhancer disabled. SFT and ART use the same inference configuration. For each model, the reported scores are averaged over three scoring rounds on the same set of generated waveforms.

Compared with AuK base, SFT increases EMR from 7.58\% to 11.63\% and CR from 75.78\% to 91.88\%, with only a small increase in IFR. ART then raises EMR to 15.02\% and IFR to 51.98\%, with CR falling to 86.51\%. The change from SFT to ART suggests a trade-off between following the editing instruction and preserving unrelated audio content.

\textbf{Challenge submission.}
To account for variations in generation quality across random seeds~\cite{jin2026scaling,zhang2026abss}, we preselected seeds using publicly available MMAE samples and their associated rubrics, and retained the resulting seed configuration for submission. As shown in Table~\ref{tab:challenge}, Muguet achieved an EMR of 21.13\%, outperforming the baseline by 14.13\% points and ranking second in the single-model track.

\section{Conclusion}
\label{sec:conclusion}

In this work, we proposed Muguet, an audio editing system that improves instruction following and consistency preservation through supervised fine-tuning on large-scale paired data and reinforcement learning guided by fine-grained rubrics.

\clearpage
\balance
\bibliographystyle{IEEEbib}
\bibliography{strings}

\end{document}